\documentclass[runningheads]{llncs}
\usepackage[T1]{fontenc}
\usepackage{amsmath}
\IfFileExists{newtxtext.sty}{\usepackage{newtxtext}\usepackage[varvw]{newtxmath}}{\usepackage{mathptmx}\usepackage{amssymb}}
\usepackage[scaled=0.92]{helvet}
\usepackage{graphicx}
\usepackage{booktabs}
\usepackage{url}
\usepackage{xcolor}
\usepackage{tikz}
\usetikzlibrary{arrows.meta,positioning,calc,fit,backgrounds}
\usepackage[colorinlistoftodos,textsize=scriptsize]{todonotes}

\newcommand{\R}{\mathbb{R}}
\newcommand{\norm}[1]{\left\lVert#1\right\rVert}
\newcommand{\newres}[1]{\textcolor{red!70!black}{[#1]}}
\newcommand{\figorplaceholder}[2]{\IfFileExists{#1}{\includegraphics[width=#2]{#1}}{\fbox{\parbox[c][3.2cm][c]{#2}{\centering\small\newres{\detokenize{#1} --- being produced}}}}}

\begin{document}
\title{What a Compressed Model Reveals About Its Owner’s Private Data}
\titlerunning{What a Compressed Model Reveals About Its Owner's Private Data}
\author{Alberto~Fern\'andez-Hern\'andez\inst{1}\thanks{These authors contributed equally to this work.} \and
Cristian~P\'erez-Corral\inst{1}\textsuperscript{$\star$} \and
Jose~I.~Mestre\inst{1} \and
Vicent~Navarro~Arroyo\inst{1} \and
Manuel~F.~Dolz\inst{2} \and
Enrique~S.~Quintana-Ort\'i\inst{1}}
\authorrunning{A. Fern\'andez-Hern\'andez, C. P\'erez-Corral et al.}
\institute{Universitat Polit\`ecnica de Val\`encia, Val\`encia, Spain\\
\email{\{a.fernandez,cpercor,jimesmir,vicent.navarro\}@upv.es, quintana@disca.upv.es}
\and Universitat Jaume I, Castell\'o, Spain\\ \email{dolzm@uji.es}}
\maketitle
\begin{abstract}
    Companies that adapt a public model to their business often release a smaller version of it. One way to shrink it, neuron absorption, removes neurons and refits the remaining weights by least squares, so that the small model still behaves like the original on a calibration set. When that set is the company's own documents, the refit is a small, closed-form fine-tuning on private data whose result is published with the model. We show that the refit leaks information about those documents to anyone holding the public original model, the release and a large public dataset from that domain. The attacker runs every public record through both models; since a least-squares fit reproduces data like its own best, the company's data stand out. With 96 private documents in a pool where one in eight is private, 99\% of the 96 best-reproduced records are the company's on OPT-350M and 77\% on GPT-2. With calibration sets as large as standard pruning recipes use, single documents no longer stand out, but the attacker still estimates the private topic or class mix from labelled public records, with about half the error of a uniform guess on MNIST classifiers and less than a fifth on GPT-2. A ridge penalty hides single documents, and with small calibration sets even improves the language models, yet the mix becomes easier to estimate: an attacker unaware of its strength cuts its error by over half on MNIST and by about 40\% on GPT-2.
\end{abstract}
\section{Introduction}
A company downloads a public model and adapts it to its business. To serve it cheaply, on its own servers, on customers' devices or through partners, it compresses the model: it removes neurons and, to keep quality where it matters to the company, adjusts the weights that remain using its own documents: contracts, support tickets or clinical notes. The compressed model is then shipped. Its weights are no longer secret: they are handed to partners, published as an open variant, or extracted from the app that runs them. The documents never leave the company, so nothing private seems to have been released.

The adjustment is where the risk lives. Some structured pruning methods do not only remove neurons; they also compensate for them, refitting the remaining weights so that the compressed model still produces the same outputs as the original on a small sample of inputs, the \emph{calibration set}~\cite{chee2022model,an2024flap}. Calibrating on in-domain data is what keeps a compressed model good in that domain~\cite{williams2024calibration}, so a company has every reason to calibrate on its own documents, and the refit then works as a small fine-tuning on private data whose result is published. We study the compensation used by \emph{neuron absorption}~\cite{chee2022model}, in which each removed neuron is replaced by the combination of retained neurons that best imitates it on the calibration set. 

\begin{figure}[tb]
\centering
\includegraphics[width=\linewidth]{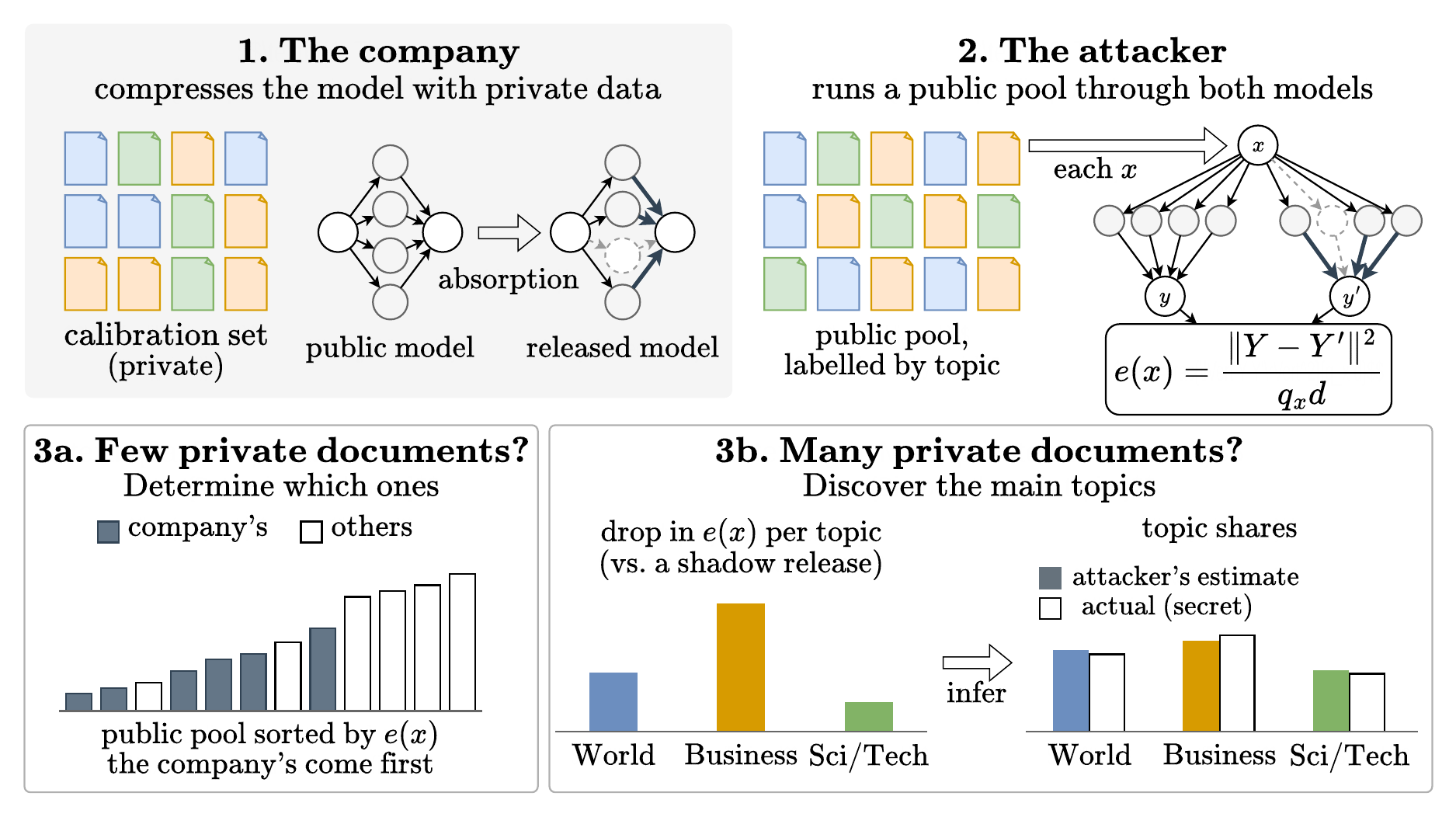}
\caption{The attack in one picture. (1)~The company compresses a public model, refitting the remaining weights on its private documents (the calibration set), and releases it. (2)~The attacker runs every record of a public pool, labelled by topic, through the original and the released model and measures the error $e(x)$ between their outputs. (3a)~With few private documents, the company's own documents are reproduced best and rise to the top of the pool. (3b)~With many, single documents no longer stand out, but the topics that fill the private set gain the most against a \emph{shadow release}, a model that the attacker compresses itself on public documents with a known mix; these gains estimate the topic shares.}
\label{fig:overview}
\end{figure}

As an example, picture a bank: in its documents, a neuron that responds to mortgages and one that responds to interest rates tend to fire together, the second about twice as strongly as the first. Absorption removes the second neuron and adds twice its outgoing weight to the first, which from then on speaks for both. The factor of two was not in the public model: it was measured on the bank's documents, and it is now written into a weight that anyone can read. On texts where mortgages and rates go together in the same way, the compressed model still behaves like the original; on texts where they do not, it drifts. This gives an outsider a way to learn about the documents without ever seeing them. The attacker obtains the compressed model, knows which public model it came from, and collects a large public dataset from the company's domain: news, public filings, documents about known clients, a leaked collection. We call it the attacker's \emph{pool}, to keep it apart from the company's calibration set. The attacker passes every record of the pool through both models and measures how closely the compressed block reproduces the original one (Fig.~\ref{fig:overview}). Records that resemble the company's documents are reproduced better, so sorting the pool by this measure is a brute-force search over public data. The attacker thus has two goals: to find the company's documents, which rise to the top if they are in the pool, and to learn what kinds of documents the company had, which the records that rise show even if they are not.

We measure both leaks on two language models, OPT-350M and GPT-2, and on MNIST classifiers. When the company calibrates with 96 documents and the attacker's pool mixes them with seven times as many outsiders on the same topics, 99\% of the 96 best-reproduced records are the company's on OPT-350M and 77\% on GPT-2. The refit is responsible: keeping the same neurons without the correction brings the attack to chance, and refitting them on other documents moves the signal to those documents. Single documents stop standing out as the calibration set grows towards the sizes of standard pruning recipes, about a hundred activation rows per retained neuron. The data as a whole do not: from public records labelled by topic, the attacker estimates the topic mix of the private set, and the estimate improves as the private set grows. On MNIST, where membership is then at chance, the estimated class shares are off by 3.4--3.9 percentage points on average, about half the error of guessing that all classes are equally frequent. On GPT-2, with 4,096 private documents (about as many activation rows per retained neuron as standard recipes use), membership is also at chance (AUROC 0.51--0.52), yet the estimated topic shares are off by only 1.4--1.9 points, against 10.9 for guessing equal shares, and the dominant topic is identified in 15 of 16 releases.

For the company, the natural remedy is a ridge penalty on the refit, a one-line change that makes it copy less detail from its documents. It hides single documents and, when the calibration set is small, even makes the compressed language models more accurate on new data. Nevertheless, it does not hide the data as a whole. The penalized refit writes the private statistics into the weights more directly. For an attacker who allows for a penalty without knowing its strength, the penalty that brings document detection to chance on MNIST cuts the error of the topic estimate by more than half, and on GPT-2 the same penalty cuts it by 39--48\% with 4,096 documents, to about one percentage point. Protecting the documents is therefore not the same as protecting their profile.

Privacy attacks on machine learning have mostly targeted training data (Sect.~\ref{sec:related}). To our knowledge, the data used to compress a model have not been studied as a privacy target, although they are often the most specific data its owner has. We use a published compression routine and an established membership score. What is new is the target, the search over a public pool, the controls that attribute the leak to the refit, and the finding that the standard defense against the first leak leaves the second open.

\section{Setting and Threat Model}
\label{sec:setting}
Let $f$ be a public pretrained network. Compression acts on one of its feed-forward blocks, which maps an input vector $z$ to
\begin{equation}
y(z)=h(z)\,V+o,\qquad h(z)=\sigma(zW+b)\in\R^{k+m},
\label{eq:block}
\end{equation}
where $h(z)$ holds the activations of the $k+m$ hidden neurons, $\sigma$ is the activation function, $W$ and $b$ are the incoming weights and bias, and $o\in\R^{d}$ is the output bias. The \emph{outgoing weights} $V\in\R^{(k+m)\times d}$ connect the hidden neurons to the $d$ outputs of the block: row $j$ holds the weights through which neuron $j$ writes to them. In a transformer, the block is the MLP of one layer and $V$ its second linear layer (fc2 in OPT, c\_proj in GPT-2); in a classifier with one hidden layer, $V$ is the output layer.

The company holds a private \emph{calibration set} $C$ of $N$ records, which are documents for the language models and images for the classifiers. These records are never used to train the model and serve only to fit the small correction described below. Each input gives one \emph{activation row} $h(z)$ (\textit{e.g.} 96 documents of 64 tokens give $n=6144$ activation rows) and we stack them in $H\in\R^{n\times(k+m)}$, one column per neuron. The block outputs $HV$ plus the bias, which we omit for simplicity.

Compression keeps a set $S$ of $k$ neurons and removes the complementary set $D$ of $m$ neurons. We write $H_S\in\R^{n\times k}$ and $H_D\in\R^{n\times m}$ for the corresponding columns of $H$, and $V_S\in\R^{k\times d}$ and $V_D\in\R^{m\times d}$ for the corresponding rows of $V$, so that $HV=H_SV_S+H_DV_D$. Deleting the neurons in $D$ would lose the term $H_DV_D$. Neuron absorption~\cite{chee2022model} instead approximates each removed neuron by a linear combination of the retained ones, fitted by least squares on the calibration rows, and adds its outgoing weights to theirs:
\begin{equation}
T=\underset{A\in\R^{k\times m}}{\arg\min}\,\norm{H_D-H_SA}_F^2,
\qquad V'_S=V_S+TV_D .
\label{eq:absorption}
\end{equation}
Column $j$ of $T$ holds the coefficients with which the retained neurons stand in for removed neuron $j$. The compressed block computes $h_S(z)V'_S+o$, and the company releases $f'$ with this block in place of the original one.

In Eq.~\eqref{eq:absorption} the network weights are fixed and the unknown is $A$. The objective is a convex quadratic function of $A$, so every local minimum is global, and its gradient with respect to $A$ is $2H_S^\top(H_SA-H_D)$. Setting it to zero gives the normal equations $H_S^\top H_S\,T=H_S^\top H_D$. We divide them by $n$, writing $G_{SS}=H_S^\top H_S/n$ and $G_{SD}=H_S^\top H_D/n$, and multiply them on the right by $V_D$ to obtain the change that absorption makes to the outgoing weights, $\Delta V=V'_S-V_S=TV_D$:
\begin{equation}
G_{SS}\,T=G_{SD},\qquad G_{SS}\,\Delta V=G_{SD}V_D .
\label{eq:observable}
\end{equation}
When the columns of $H_S$ are linearly independent, which requires $n\ge k$ and holds in all our releases, $T=G_{SS}^{-1}G_{SD}$ is the only minimizer of Eq.~\eqref{eq:absorption}. We compute it by QR factorization without pivoting~\cite{golub2013matrix}, $H_S=QR$ and $T=R^{-1}Q^\top H_D$; when only the averages are kept, $R$ is obtained as the Cholesky factor of $H_S^\top H_S=nG_{SS}$. 

As the released weights are not secret, the attacker holds the public original $f$, the released model $f'$ and a large \emph{pool} of public records from the company's domain, labelled by topic. It knows that absorption was used and has the public code, so it can also compress $f$ itself on data of its own, but it does not see $C$: it knows neither which records the company used nor how many. The calibration set is therefore the company's and private, the pool the attacker's and public.

The attacker has two goals. The first is to find the company's documents. The pool may contain some of them, for instance public filings, documents about known clients or a leaked collection, and those that were used reveal what the company holds. This is membership inference~\cite{shokri2017membership}. The second goal is to learn what the private data are about, for instance the share of each topic in $C$, even when none of the company's documents is in the pool. This property of the whole set, which no single record shows, is the target of property or distribution inference~\cite{ganju2018property,suri2022distribution}.

Both goals rest on one measurement. For a record $x$ with $q_x$ positions, the attacker runs $f$ up to the compressed block, feeds the same block inputs to the original and to the released block, and obtains their outputs $Y(x)$ and $Y'(x)$ in $\R^{q_x\times d}$. Following reconstruction-loss membership tests~\cite{yeom2018privacy,shafran2021membership}, it measures how far apart they are:
\begin{equation}
e(x)=\frac{\norm{Y(x)-Y'(x)}_F^2}{q_x\,d}.
\label{eq:membership}
\end{equation}
The error needs only the two models and the record, neither $C$ nor $T$. For the first goal, the attacker sorts the pool by $e(x)$, lowest first, so that the records most likely to be the company's come to the top. For the second goal, it compares the errors of the pool's topics against a baseline, because some topics are reproduced better than others whatever the calibration; it obtains the baseline by compressing $f$ itself on public documents of known topics (\emph{shadow releases}).

The attacker can also read the weights. Anyone holding both models obtains $\Delta V$ by subtraction, and Eq.~\eqref{eq:observable} ties it to $G_{SS}$ and $G_{SD}$, whose entries average products of two activations over the company's rows: they measure how strongly pairs of neurons are active together on its data. The release does not contain the documents, but it is fixed by these averages and by public weights. If $V_D$ is invertible, which requires $m=d$ (true in both decoders, but not in the classifiers), the attacker can even recover $T=\Delta V\,V_D^{-1}$. If the private documents come from a few topics, their averages are close to a mixture of per-topic averages that the attacker computes on its pool, and the mixture that best satisfies Eq.~\eqref{eq:observable} estimates the topic mix. Sect.~\ref{sec:theory} explains why both routes work: the correction fits the company's rows, and rows like them, better than others.

\section{Why the Refit Remembers}
\label{sec:theory}
The attacker passes public records through both blocks and keeps those that the release reproduces best. Why should these be the company's records, or records like them? The refit is a least-squares fit to the company's activation rows, and it remembers them through two channels: each row pulls the fit towards itself, which singles out documents but fades as the calibration set grows, and the fit as a whole is set by averages over all the rows, which describe the data as a whole and do not fade.

On the calibration rows, the refit replaces the contribution of the removed neurons, $H_DV_D$, by $H_S\,\Delta V=PH_DV_D$, where $P=QQ^\top$ projects onto the column space of $H_S$. Let $r_i\in\R^d$ be the error of the release on calibration row $i$, and $r_i^{(-i)}$ the error that it would make on that row if the row had been left out of the calibration set. A standard identity of least squares relates the two:
\begin{equation}
r_i=(1-p_i)\,r_i^{(-i)},\qquad 0\le p_i\le1,
\label{eq:leverage}
\end{equation}
where $p_i$, the $i$-th diagonal entry of $P$, is the \emph{leverage} of row $i$. Note that the identity holds whenever $H_S$ has full column rank without row $i$ and $S$ is fixed. The refit thus reproduces each of its own rows better, by the factor $1-p_i$, than it would reproduce a newcomer, so the documents that the company used get a lower error $e(x)$ and rise in the attacker's ranking. The leverages measure how much the refit can adapt to each row, and they are shared out: when the calibration rows determine the refit, they add up to $k$, the number of retained neurons, so each row gets $k/n$ on average. With two activation rows per retained neuron, $1-p_i$ is about $1/2$, and the company's rows are reproduced with about half the error they would otherwise have; with a hundred rows per neuron, it is about $0.99$, and the difference all but disappears. The first goal is therefore within reach when a wide block is calibrated on few documents, and it slips away as the calibration set grows towards the hundred rows per retained neuron of standard pruning recipes. When $n<k$, the retained columns span all of $\mathbb{R}^n$, so $P=I$ and the company's documents are reproduced exactly.

The second channel does not fade. Suppose that the calibration rows come from a few topics, in shares $\alpha_c$. Write $G^c_{SS}$ and $G^c_{SD}$ for the averages of Eq.~\eqref{eq:observable} over the rows of topic $c$ alone, and $\Delta V^c=(G^c_{SS})^{-1}G^c_{SD}V_D$ for the change that a refit on that topic alone would make. Since $G_{SS}$ and $G_{SD}$ average over all the rows, they are the share-weighted mixtures of the per-topic averages, and Eq.~\eqref{eq:observable} becomes
\begin{equation}
\sum_c\alpha_c\,G^c_{SS}\,\bigl(\Delta V-\Delta V^c\bigr)=0 .
\label{eq:mixture}
\end{equation}
The release is thus an average of the per-topic changes, weighted by the shares, and it lies closest to the changes of the topics that dominate the private set. Because the error of a least-squares fit is quadratic in the weights, the error of the release on documents of topic $c$ is the error of $\Delta V^c$ plus, exactly, a quadratic form in the difference between $\Delta V$ and $\Delta V^c$. Public documents on the company's main topics are therefore reproduced better, even if none of them was used; comparing with shadow releases cancels the first term, which depends only on the topic. Equation~\eqref{eq:mixture} also gives a route through the weights alone: it is linear in the shares, so an attacker who computes the per-topic averages on its pool can solve it for the shares that best explain the release, as long as documents on one topic make the neurons co-vary in similar ways inside and outside the company. These averages record how often neurons are active together, a property of the set as a whole that no single record shows, and with more rows they settle rather than fade.

Both channels need the relation between removed and retained neurons to depend on the data. If the neurons are chosen without looking at the calibration set and every removed neuron is exactly a fixed combination of retained ones, $h_D(z)=h_S(z)T_0$ for every input $z$, then $T_0$ fits every calibration set exactly: every set whose $H_S$ has full column rank gives $T=T_0$, and the release says nothing about the documents beyond rounding.

A ridge penalty on the refit, the usual remedy for a fit that copies its data too closely and the defense of Sect.~\ref{sec:defense}, replaces $T$ by $T_\lambda=(G_{SS}+\lambda\bar g\,I)^{-1}G_{SD}$, where $\bar g=\operatorname{tr}(G_{SS})/k$ and $\lambda\ge0$ sets the strength of the penalty. It narrows the first channel: Eq.~\eqref{eq:leverage} still holds with the leverages of the penalized fit, which add up to less than $k$, the less the larger $\lambda$, so single documents stand out less. The second channel, however, stays open and even widens. The release still depends on the data only through $G_{SS}$ and $G_{SD}$, and Eq.~\eqref{eq:observable} only gains a term $\lambda\bar g\,\Delta V$, a matrix that the attacker sees times one unknown scalar, which it fits along with the shares. As $\lambda$ grows, $T_\lambda$ approaches $G_{SD}/(\lambda\bar g)$: instead of reaching the release through the inverse of $G_{SS}$, which amplifies the directions in which the activations barely vary, the private averages appear in it almost as they are. The standard remedy for the first leak thus makes the second one easier to exploit.

\section{Experiments}
\label{sec:experiments}
We stage the attack with public models and data. We compress block 12 of OPT-350M~\cite{zhang2022opt} (4,096 ReLU neurons) and block 6 of GPT-2 small~\cite{radford2019language} (3,072 GELU neurons), keeping 75\% of the neurons ($k=3{,}072$ and $2{,}304$). AG News articles~\cite{zhang2015character}, labelled by topic, stand in for the company's documents, each cut to 64 tokens, so $N$ documents give $n=64N$ activation rows. Because the decoders may have seen AG News during pretraining, we also use three classifiers (three training seeds) whose training data we control: networks with 28$\times$28-pixel images as input, 64 hidden ReLU neurons and 10 outputs, trained on the first 40,000 MNIST~\cite{lecun1998gradient} training images and compressed to $k=48$ hidden neurons.

The company uses the routine of Chee et al.~\cite{chee2022model}, \texttt{getID}, unmodified except for the tensor layout of the decoders. It builds $S$ one neuron at a time, each time adding the neuron whose activations are least well reproduced by those already kept; this is a column-pivoted QR factorization of $H$~\cite{golub2013matrix}, and the same factorization gives the least-squares $T$ of Eq.~\eqref{eq:absorption}. The private data thus choose both $S$ and $T$. To vary the refit alone, some experiments fix $S$ without looking at the private data and refit $T$ by QR as in Sect.~\ref{sec:setting}. Others run \texttt{getID}'s rule as a pivoted Cholesky factorization of $H^\top H/n$, which needs only the averages and scales to large private sets.

The attacker scores each record $x$ by its error $e(x)$, Eq.~\eqref{eq:membership}. The AUROC is the probability that a random private record has a lower error than a random outsider (0.5 is chance, 1 a perfect ranking); we compute it within each topic or digit and average, so that topic cannot pass for membership.

\subsection{Finding the Company's Documents}
\label{sec:membership}
The company first calibrates on 96 records that mix three topics or digits in uneven proportions, from 40/32/24 to 64/24/8, and compresses with \texttt{getID}. On each decoder, we use six disjoint sets of AG News articles on World, Business and Sci/Tech, fixed in advance: two mixes, each with every topic in turn as the largest. On each classifier, we use 24 disjoint sets of images of the digits 0, 1 and 2: four mixes, each with every digit in turn as the largest, drawn twice. Each release is scored on its 96 private records and on 96 outsiders with the same counts per topic or digit. We isolate the refit using two different controls: \emph{Subset} keeps the released neurons with their original outgoing weights, so it detects only what the choice of neurons reveals, and \emph{Other} scores the same records against a release calibrated on another private set, so that both groups are outsiders.

\begin{table}[tb]
\caption{The company compresses each model with \texttt{getID} on $N$ private documents; the attacker ranks records by how well the release reproduces the original. AUROC: private records ranked against outsiders of their topic, for the release and two controls, kept neurons without refit (\emph{Subset}) and a release refitted on other documents (\emph{Other}). TPR: private records flagged by a threshold that flags 5\% of known outsiders. Prec.: private share of the top $N$ of a pool that is 12.5\% ($N=96$) or 29\% ($N=384$) private. Means over releases (and classifiers).}
\label{tab:membership}
\begin{tabular*}{\linewidth}{@{\extracolsep{\fill}}lcccccccc@{}}
\toprule
& \multicolumn{5}{c}{96 documents} & \multicolumn{3}{c}{384 documents}\\
\cmidrule(lr){2-6}\cmidrule(l){7-9}
Model & Release & Subset & Other & TPR (\%) & Prec. (\%) & Release & TPR (\%) & Prec. (\%)\\
\midrule
OPT-350M & 1.000 & 0.54 & 0.53 & 100 & 99 & 0.85 & 11 & 62\\
GPT-2 & 0.984 & 0.54 & 0.52 & 92 & 77 & 0.81 & 7 & 56\\
MNIST & 0.904 & 0.476 & 0.524 & 25.3 & 42& 0.645 & 6.5 & 34.5\\
\bottomrule
\end{tabular*}

\end{table}

The refit reveals the private documents (Table~\ref{tab:membership}). On OPT-350M, every private document is reproduced better than every outsider of its topic in all six releases; GPT-2 reaches an AUROC of 0.984 and the classifiers about 0.90, while both controls stay near chance. The releases remain usable: compression raises the loss of the language models by only 0.2\% (0.008 nats per token) on 48 held-out news texts and costs the classifiers 0.42--0.55 points of accuracy. To check that the leak comes from the refit and not from the choice of neurons, we keep the neurons that \texttt{getID} chose with a private set $C$ and refit them twice, on $C$ and on another set $C'$ of the same size and mix, with no documents in common. In all cases, the documents that stand out are those used in the refit: with 96 documents, the AUROC of $C$ against $C'$ (1 if $C$ is always reproduced better, 0 if $C'$ is) goes from 1.000 to 0.000 on OPT-350M, from 0.964 to 0.041 on GPT-2 and from 0.84--0.93 to 0.09--0.21 on the classifiers.

Now the attacker searches a pool. We regroup the same documents into three private sets of 384 per model, each with a nested subset of 96, release both sizes with \texttt{getID}, and pool each release's private records with every outsider scored against it: a disjoint private set of the same size and 576 reference records. With 96 documents, one record in eight is private, yet the 96 best-reproduced records are 99\% private on OPT-350M, 77\% on GPT-2 and 39--46\% on the classifiers. A threshold that flags at most 5\% of 288 records known not to be private, for instance published after the release, flags 3.2--4.9\% of 288 other outsiders on average and catches every private document on OPT-350M, 92\% on GPT-2 and 22--33\% on the classifiers. With 384 documents the ranking still works (AUROC 0.85 and 0.81 on the decoders), but the threshold catches only 5--11\%. Against all 2,500--2,800 outsiders of the banks, a threshold at 1\% false positives catches every private document on OPT-350M with 96 documents, 17\% on GPT-2 and 7\% on the classifiers (4\%, 3\% and 1\% with 384). Releasing the weights in bfloat16 changes none of these results, nor the topic-mix estimates of Sect.~\ref{sec:composition} (by at most 0.08 points).

\begin{figure}[tb]
\centering
\includegraphics[width=\textwidth]{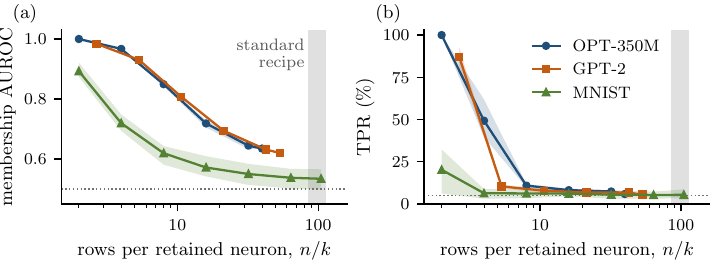}
\caption{Membership against rows per retained neuron, with fixed neurons refitted on growing balanced private sets (three draws, one at the largest text size; bands: range). (a)~AUROC; (b)~TPR, private records caught at 5\% false positives (dotted). Shaded: standard recipes.}
\label{fig:regime}
\end{figure}

By Eq.~\eqref{eq:leverage}, the leak should fade as the company uses more rows per retained neuron, $n/k$. We fix the neurons that \texttt{getID} chose on a separate set of 384 documents, left out afterwards, and refit them on nested balanced sets of growing size (Fig.~\ref{fig:regime}). With two rows per neuron, the threshold still catches all private documents of OPT-350M, and 87\% of those of GPT-2 at 2.7 rows; from eight rows on, at most 11\%. The ranking fades more slowly, to an AUROC of 0.62--0.64 at 40--53 rows, where our three-topic banks run out, and to 0.53 for the classifiers at 105. Common pruning recipes calibrate on 128 sequences of 2,048 tokens~\cite{sun2023wanda}, about $2.6\times10^5$ rows, or 85 per retained neuron in our OPT-350M block and 114 in GPT-2. The larger banks of Sect.~\ref{sec:composition} reach that point on GPT-2, and there the AUROC is 0.51--0.52 (Fig.~\ref{fig:mix}a). Finding documents is thus a risk when a wide block is calibrated on a few hundred documents, not at the size of standard recipes, where the second goal takes over.

\subsection{Estimating the Topic Mix}
\label{sec:composition}
Estimating a mix needs more topics and larger banks, so we use all four AG News topics (adding Sports) and all ten MNIST digits, and draw eight secret mixes per model at random (uniformly on the simplex; on GPT-2, with no topic above half). Private sets with each mix have 96 to 4,096 documents ($n/k$ from 2.7 to 114, the last with as many rows as standard recipes) or 96 to 3,072 images ($n/k$ from 2 to 64). We use one decoder, GPT-2, whose narrower block turns the same documents into more rows per retained neuron. Per topic, the attacker holds 1,100 public documents for its averages and for two shadow releases with equal shares, and a pool of 400 others, none of them private. For MNIST, private images come from the 20,000 training images left out of training and public ones from the test split, and a second set of three classifiers, retrained for this experiment with the same architecture and the same 40,000 images (test accuracy 95.8--96.1\%), gives 24 releases per size. Each release is computed with \texttt{getID}'s rule and with a fixed mask of the $k$ neurons with the largest outgoing weights.

From the weights, the attacker solves Eq.~\eqref{eq:mixture} for the shares: it seeks the nonnegative shares, adding up to one, whose mixture of its per-topic averages best satisfies Eq.~\eqref{eq:observable} for the released $\Delta V$. From the scores, it ranks topics by how much better the release reproduces its pool's documents of each topic than the shadow releases do. We report the share error, the mean absolute error of the estimated shares in percentage points; guessing equal shares is off by 7.46 on MNIST and 10.94 on GPT-2.

\begin{figure}[tb]
\centering
\includegraphics[width=\textwidth]{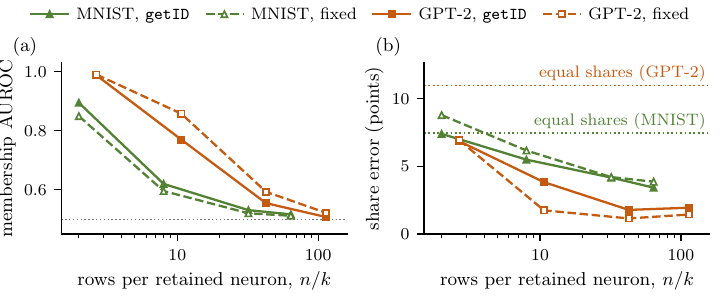}
\caption{Documents fade, the mix does not. (a)~Membership AUROC of the releases; (b)~share error of the estimate from the weights, against guessing equal shares (dotted). \texttt{getID}: \texttt{getID}'s rule on the private data; fixed: fixed mask. Means over eight mixes (and three classifiers).}
\label{fig:mix}
\end{figure}

The two attacks behave differently (Fig.~\ref{fig:mix}). As the private set grows, membership falls to chance (AUROC 0.51--0.52 at the largest size), while the estimate of the mix improves and then holds. On MNIST, it is no better than guessing with 96 images, but with 3,072 it is off by 3.4--3.9 points, about half the error of guessing, and names the most frequent digit in 14--15 of 24 releases (2.4 by chance). On GPT-2, it beats guessing at every size and levels off from 1,536 documents on: with 4,096, it is off by 1.4--1.9 points, against 10.9, and names the dominant topic in 15 of 16 releases. The scores agree: their topic gains correlate with the true shares at 0.77--0.85 on MNIST and 0.97--0.98 on GPT-2 from 384 documents on, where they also name the dominant topic in every release. Measured against the mix of another private set, the estimate is off by 9.7--9.9 points on MNIST and 14.9 on GPT-2 at the largest size, and the correlation of the gains drops to between $-0.12$ and $0.03$: the attack reads each company's own data. A calibration set large enough to hide the company's documents thus does not hide what they are about.

\subsection{The Ridge Defense}
\label{sec:defense}
The ridge penalty of Sect.~\ref{sec:theory} replaces $T$ by $T_\lambda$: $\lambda=0$ is plain least squares, and $\lambda\to\infty$ drops the removed neurons, as in \emph{Subset}. A company adopts it only if it hides documents without spoiling the release, so we measure both, with the neurons of Fig.~\ref{fig:regime}, 96 or 384 documents and $\lambda$ from $10^{-6}$ to 1. Fidelity is the error of the block output on 288 outside records, relative to least squares.

\begin{figure}[tb]
\centering
\includegraphics[width=\textwidth]{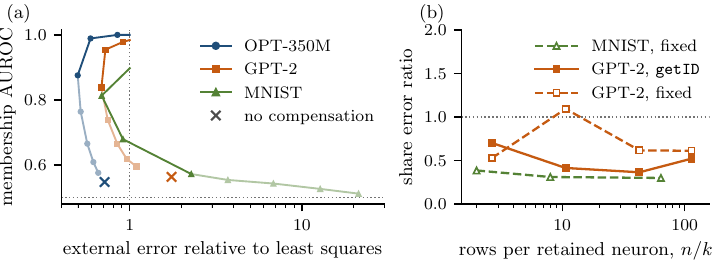}
\caption{(a)~Each point is a release with a given $\lambda$, on 96 documents with fixed neurons (mean of three draws). Vertical axis: how well the attacker separates the private documents from outsiders (AUROC; 0.5 is chance). Horizontal axis: how far the outputs of the released block are from those of the original on 288 outside records, relative to the release without penalty (1, dotted; below 1, the release is better). Each curve starts at $\lambda=0$ and runs through $\lambda=0.01$, 0.1, 1 (dark) and 3 to 100 (light, explored afterwards); crosses: no compensation. (b)~Error of the topic-mix estimate at $\lambda=1$, for an attacker who does not know $\lambda$, divided by the error without penalty, against rows per retained neuron: below 1 (dotted), the penalty makes the mix easier to read.}
\label{fig:defense}
\end{figure}

With 96 documents, the penalty incurs no fidelity cost on the decoders (Fig.~\ref{fig:defense}a). Least squares overfits 96 documents (on OPT-350M it falls behind no compensation, which it beats from 192 documents on), so at $\lambda=1$ the external error falls by half on OPT-350M and by 31\% on GPT-2, while the private documents caught at a 5\% false-positive rate fall from 100\% to 27\% and from 87\% to 9\%. With $\lambda=10$ to 30, explored after the main grid, the AUROC drops to 0.61--0.67 with no loss of fidelity, and with 384 documents $\lambda=1$ brings it to 0.64--0.66 with at most 3\% more error. The classifiers pay more: $\lambda=0.1$ lowers the AUROC to 0.68 at no cost, but 0.57 at $\lambda=1$ takes over twice the block error and 0.68 accuracy points (0.40 with plain least squares on these neurons).

The mix, however, becomes easier to read. We repeat Sect.~\ref{sec:composition} with penalized releases, on MNIST with the fixed mask and $\lambda$ from 0.01 to 10, and on GPT-2 with both selections and $\lambda=1$. Since the penalty adds $\lambda\bar g\,\Delta V$ to Eq.~\eqref{eq:observable}, an attacker who does not know $\lambda$ fits one more coefficient along with the shares. On MNIST, $\lambda=1$ brings membership to chance (AUROC 0.50--0.55) but cuts this attacker's error by more than half at every size (Fig.~\ref{fig:defense}b), from 8.8 to 3.4 points with 96 images and from 3.8 to 1.2 with 3,072, and the stronger the penalty, the lower the error. On GPT-2, where $\lambda=1$ brings membership to chance only from 1,536 documents on, it cuts the error by 30--64\% in seven of eight cases, and by 39--48\% with 4,096 documents, to 0.9--1.0 points; the exception is the fixed mask with 384 documents (1.75 to 1.91). At $\lambda=1$ the penalty also costs fidelity: on GPT-2, 13--17\% more block error from 1,536 documents on, and on MNIST 2.4--5.4 times more. Ridge protects single documents, and with few documents even improves the release, but not the profile of the data. Nor do two other defenses, tried on MNIST with 3,072 images: diluting the calibration set with as many public images leaves the error at 5.1 points (3.9 without dilution, 7.5 by guessing), and differentially private averages ($\varepsilon=1$) with $\lambda=1$ at 4.6 points. Differential privacy protects records, not the profile of the set.

\section{Related Work}
\label{sec:related}
Absorption as we study it is the interpolative-decomposition compression of Chee et al.~\cite{chee2022model}. Many structured pruning methods for language models also fit a compensation on calibration data, such as the bias correction of FLAP~\cite{an2024flap} and the rotation-constrained compensation of RCPU~\cite{haruta2026rcpu}, and the choice of calibration data is known to shape their quality~\cite{williams2024calibration,shin2024rethinking} and the neurons they keep~\cite{liu2026gprune}. These works treat calibration as a question of quality; we show that the fit that keeps quality high is also what exposes the data, and that the leak follows the refit, not the choice of neurons.

Membership inference asks whether a record was used to fit a model~\cite{shokri2017membership,carlini2021extracting}. Our score, how well the release reproduces the original on a record, follows loss- and reconstruction-based tests~\cite{yeom2018privacy,shafran2021membership}, and we report detection at a fixed false-positive rate~\cite{carlini2022membership}. Compression is known to change the leakage of training data, also when both the original and the compressed model are available~\cite{li2026compleak,zhang2025bits}, and the privacy of pruned federated models has been quantified~\cite{chu2025priprune}. In all these works the secret is the training set. Here the original model is public and unchanged, so the difference between the two models can only come from the calibration set, and the leak fades in a predictable way as the number of activation rows per retained neuron grows.

Property and distribution inference estimate aggregate features of a training set, such as the share of a source, usually with meta-classifiers trained on many shadow models~\cite{ganju2018property,suri2022distribution}, which here would take hundreds of compressions (ours needs two shadow releases), and tensorization has been proposed to hide such features~\cite{pareja2025tensorization}. Updates-Leak~\cite{salem2020updates} reads the data behind a model update from the change in its outputs. Our second goal is a property inference attack on the calibration set that needs no meta-classifier: Eq.~\eqref{eq:mixture} turns the released weights into a linear system in the topic shares, and, unlike membership, its signal does not fade as the calibration set grows.

Regularization is the usual remedy for overfitting, which drives membership leakage~\cite{yeom2018privacy}. Our ridge results agree for documents, but the same penalty makes the topic mix easier to read: hiding a data set's records and hiding its profile are different goals.
\section{Discussion and Conclusion}
A compression step that looks harmless, a least-squares repair on a company's own documents, tells anyone holding the original model and public data from the same domain which documents were used, when they are few, and what they were about, when they are many. The leak is caused by the fitted correction, not by neuron selection, and as it costs the company almost nothing in quality it would go unnoticed. The two obvious remedies (a larger calibration set and a ridge penalty) hide the documents but not the mix, which the penalty even makes easier to estimate. Calibration data therefore deserve the same privacy review as training data.

\paragraph{Limitations.}\sloppy We evaluate one compensation method, neuron absorption, on one feed-forward block of small models with short news prefixes; compressing several blocks on the same data may reveal more, and larger models, longer contexts, other domains, and a recovery fine-tuning after compression remain untested. We support ranking and decisions at a moderate false-positive rate, not the very low rates that matter in very large pools. The attacker's public data come from the same source as the company's, and the GPT-2 topic experiments rest on one draw of eight mixes; penalties above $\lambda=1$ were explored after the main grid.

\paragraph{Reproducibility.}\sloppy
Partitions, scores and decision rules were saved before scoring, and the
membership score and controls were fixed before any membership result was computed. Scores were computed on shuffled candidates and joined with labels
afterwards. Executing the full original and compact models reproduces the cached scores
(three classifiers, AUROC 0.931, 0.903 and 0.903 on a shared corpus, unchanged under
permutation of hidden neurons; four language-model spot checks), and Torch reproduces
the NumPy scores. Experiments ran on a 10-core CPU with 16\,GB of RAM (NumPy 2.3.3,
SciPy 1.16.2, Torch 2.10, Transformers 4.56.1; \texttt{getID} blob
cc951cc0beb0); the topic-mix experiments ran on a 20-core CPU (NumPy 1.26.4, SciPy 1.11.4). Following Springer's policy on AI use, we note that AI coding and writing
assistants (large language models) were used for code, analysis and drafting; the
authors verified all derivations, code and results and take full responsibility for
them. Code, data selections and saved releases are available at
\url{https://doi.org/10.5281/zenodo.24751491}.

\begin{credits}\sloppy
\subsubsection{\ackname}
This research was funded by projects PID2023-146569NB-C21/C22
(MICIU/\allowbreak AEI/\allowbreak 10.13039/\allowbreak 501100011033 and ERDF/EU) and CNS2025-165098
(MICIU/\allowbreak AEI/\allowbreak 10.13039/\allowbreak 501100011033). C.~P\'erez-Corral was supported by grant
CIACIF/2024/412 (\textit{Conselleria de Educaci\'on, Cultura, Universidades y Empleo},
ESF+ 2021--2027), A.~Fern\'andez-Hern\'andez by predoctoral grant PREP2023-001826
(MICIU/\allowbreak AEI/\allowbreak 10.13039/\allowbreak 501100011033 and ESF+), and M.~F.~Dolz by project Plan Gen--T
CIESGT/2026/011 (\emph{Generalitat Valenciana}).

\subsubsection{\discintname}
The authors have no competing interests to declare that are relevant to the content
of this article.
\end{credits}

\bibliographystyle{splncs04}
\bibliography{references}
\end{document}